\documentclass[sn-mathphys,Numbered]{sn-jnl}

\usepackage[version-1-compatibility]{siunitx}

\usepackage{physics}
\usepackage{graphicx}%
\usepackage{multirow}%
\usepackage{amsmath,amssymb,amsfonts}%
\usepackage{amsthm}%
\usepackage{mathrsfs}%
\usepackage[title]{appendix}%
\usepackage{xcolor}%
\usepackage{textcomp}%
\usepackage{manyfoot}%
\usepackage{booktabs}%
\usepackage{algorithm}%
\usepackage{algorithmicx}%
\usepackage{algpseudocode}%
\usepackage{listings}%

\theoremstyle{thmstyleone}%
\theoremstyle{thmstyletwo}%

\theoremstyle{thmstylethree}%

\newcommand{\Length}{\text{L}}
\newcommand{\Klein}{\text{Klein}}
\newcommand{\Pauli}{\text{Pauli}}
\newcommand{\Fermi}{\text{Fermi}}
\newcommand{\fermi}{\text{F}}
\newcommand{\newton}{\text{N}}
\newcommand{\Planck}{\text{Planck}}

\usepackage{csquotes}
\usepackage{tensor}
\begin{document}

\title[SqRC]{On Pauli square root conjecture of the gravitational constant}


\author*[1]{\fnm{A. E. S.} \sur{Hartmann}}\email{aehart@ime.unicamp.br}

\affil*[1]{\orgdiv{Department of Applied Mathematics}, \orgname{Universidade Estadual de Campinas}, \orgaddress{\street{Rua S{\'e}rgio Buarque de Holanda, 651}, \city{Campinas}, \postcode{13083-859}, \state{SP}, \country{Brazil}}}


\abstract{Pauli conjectured, in 1934, on the possibility of the square root of the gravitational constant being related to a (known or yet unknown) coupling parameter of matter fields. Despite the fact that Pauli never formulated his idea mathematically, the square root conjecture (SqRC) appears in his writings in two striking episodes of theoretical physics in the 20th century: in 1934, when the compatibility between Dirac's theory and the law of energy conservation required the existence of massless particles; and in 1957, when the refutation of parity conservation by neutrinos and muons led to a revision of Fermi's theory. An account of this conjecture seems to be lacking in the literature. We show how deducibility was a pattern in Pauli's analysis of coupling constants, phenomenological theories, and unification. We also address the gravitoweak coupling as a particular scenario of Pauli conjecture.}

\keywords{Gravito-weak conjecture, Fermi couplings, fundamental constants.}



\maketitle

\section{Introduction}

The role of the gravitational constant in theoretical physics has received particular attention in the discussions about quantum approaches to gravity, where any good candidate to a QG theory is expected to exhibit its typical features at the Planck scale as a potential lower bound for all known interactions \cite{Sabine}. 
In this vein, the idea of a minimal length that characterizes such limiting borders between gravity and elementary particles assumes a relevance of primary order. 

However, there is evidence in the literature suggesting that the very concern with the gravitational constant might be more subtle than this. Whereas the dimensional analysis of coupling constants may give a clue on the limits of validity of their respective theory, the (in)ability to explain the nature of the interaction relies upon the own theory's structure, which also allows one to state if a physical constant is fundamental (or constitutive, in the sense that it is entailed by the theory), or phenomenological (or yet effective, meaning it supplements the theory), regardless of whether one wishes to see the corresponding interaction as fundamental or not.

Nowadays, the perspective of dealing with theories in physics as deductive systems seems to have almost no impact on the construction of new proposals. Perhaps this might be one of the reasons why the role of physical constants was mostly reduced to dimensional and quantitative analysis \cite{Duff-etal,Matsas-etal,Novello-Antunes:24}. Once deducibility is removed, methods like gluing group structures \cite{Nesti-Percacci:08}, in order to accommodate the respective physical parameters, is seen as a natural and unavoidable path towards generalization. 
But the relevance of how much deductive a theory is only becomes explicit when its testability is taken into account. By increasing the degree of deducibility of a theory, one also increases its degree of refutability. If so, then effective, or phenomenological, approaches can be viewed as the method of weakening the deducibility of physical theories by recognizing, for instance, that perturbative renormalizability is a too sharp razor to select the good candidates to admissible Quantum Field Theories.

Gravity is the perturbatively non-renormalizable interaction that experienced the transition from a representational to a phenomenological picture to the fullest. The highest level of deducibility of General Relativity (GR) is achieved with the exact vacuum solutions of Einstein's field equations. The coupling of the Einstein-Hilbert action with matter is the first step towards increasing ambiguity \cite{EIH}. The further introduction of an unknown type of matter as an additional source to the Einstein's field equations aimed to save the empirical data breaks its refutability. Thus, deducibility may provide for a better elucidation of what is called \textit{fundamental} or \textit{phenomenological} in theoretical physics. In short, testability should not be taken for granted.

A typical problem regarding both, dimensional analysis and deducibility, is the attractive nature of the gravitational constant, which drew Pauli's attention when the frontiers of physics were being challenged: first, by the \textit{prima facie} contradiction between Dirac's theory of the electron and the consequent violation of energy conservation by $\beta$ decays (1928-1934); and two decades later, when the violation of parity in $\beta$ and $\mu$ decay processes became out of question (1957). Pauli answered the first by introducing the \textit{ad hoc} hypothesis of a new chargeless massless particle, the neutrino, described by Fermi in 1934 and detected two decades later \cite{Bilenky}. The second one led to a revision of Fermi's contact theory, and then to the perturbatively renormalizable electroweak model of Salam-Glashow-Weinberg. 

In both striking episodes of nuclear physics, Pauli conjectured on the possibility of gravity appearing as an emergent phenomenon of elementary particle processes. For the only attractive nature of gravitating masses could be indicating that the square root of Newton's constant $G_N$ may correspond to a (perhaps yet unknown) physical constant $G^\ast$, say
\begin{align}\label{SqRC}
	G^\ast \sim \sqrt{G_N}  .
\end{align}

Unlike the neutrino hypothesis, which basically follows from the premise of energy conservation applied to Dirac's theory, the square root conjecture of the gravitational constant (SqRC, for short) makes explicit Pauli's view on the structure and progress of physical theories, according to which 
\begin{enumerate}
	\item[I.] A physical theory $\tau$ is called \textit{fundamental} if $\tau$ entails, hence explains, its coupling constants, rather than being supplemented by it.
	\item[II.] A physical theory $\tau$ whose set of coupling constants is introduced by hand in order to describe only one  interaction is \textit{phenomenological}.
	\item[III.] Unification follows from the reduction of the set of coupling constants and physical parameters of the merging theories. 
\end{enumerate}

Currently, the three statements above have often been reversed, mixed or simply forsaken. This could partially explain why Pauli's bold conjecture on the nature of the gravitational constant may have seemed unfit from the beginning. Thus, bringing back Pauli's logical analysis of gravity to ongoing research is a rather nontrivial task to fulfil.

The present essay is a preliminary attempt to address Pauli conjecture, with the long-term aim of to understand its place in more recent approaches to gravity \cite{Krasnov-Percacci:18,Borsten-Duff:15,Borsten:20,Krasnov:GR,Alexander-Manton:23}. Since it was never explicitly developed by Pauli, a qualitative reconstruction of the arguments (Section 3), and their respective logical situations, might be helpful, even if sketchy for the moment. 

We begin by recalling Pauli's deductive approach to physical theories (Section 2). In our view, that was the razor employed by Pauli in order to accept, refuse or even withdraw from publishing new ideas. Although very unusual in the literature on Pauli's works  \cite{Pauli:WB,Bleuler:91,Enz,Straumann:09}, the deductive approach might be a distinct tool not only from a historical perspective, as it may also provide further clarification on the status of the renormalizability of physical theories and its role on coupling parameters, a subject not fully exhausted yet.  
Quite on the contrary, the lifting of perturbative renormalization as a criteria for consistent QFTs is demanding a better statement of what is called fundamental, effective or phenomenological (see, for instance, \cite{Bonanno-etal,Buoninfante-etal}). 

Coincidently or not, the weak nuclear interactions also are perturbatively non-renormalizable, bounded by a well defined length scale, and, after gravity, the most universal\footnote{In the context of the Standard Model, only photons and gluons do not interact weakly.} among the known interactions. Since the Fermi constant $G_F$ is the only known empirical parameter to agree with relation (\ref{SqRC}), the SqRC has been interpreted, much to Pauli's displeasure, as indicating a possible  connection between gravity and weak interactions (Section 4). That seems to us another good reason to revisit Pauli conjecture.

\section{On coupling constants in theoretical physics}

Although unfashionable nowadays, the problem of how fundamental the physical constants are, and why their corresponding fields have an attractive or repulsive nature, belongs to the oldest, and still open, problems in theoretical physics. Back to the earliest days of relativistic quantum formalisms, the nature of the electric charge, for instance, was, according to Pauli (and Einstein), one of the key problems left untouched whether by relativity theory or quantum mechanics.\footnote{At this point, it seems appropriate to distinguish between the question of the nature of coupling constants and the question of its elementarity. While the second was, up to some level, changed or even made obsolete by the quantum description of interactions, as claimed by Landau in \cite[p.247]{Landau:55}, the first corresponds more directly to the general problem posed by Pauli. Hence, Enz' statement \cite[p.255]{Enz} that \enquote{the question of the atomicity of the electric charge ... was central to Pauli's thinking} should be retaken into consideration as part of the general problem at stake. In fact, Pauli has always emphasised \enquote{that electricity is atomistic in nature} \cite[\enquote*{Survey}, p.2]{Pauli:lectures1}, but the general problem is how to explain, \textit{viz}. deduce, the electric charge from the field equations, once  \enquote{the electron itself is a stranger in the Maxwell-Lorentz theory as well as in the present-day quantum theory} (\textit{ibidem}). }

In rather different historical moments (1921, 1934, 1949, 1953 and 1958), Pauli's criticism remained the same regarding the role of the coupling constants in the structure of physical theories. We dedicate this section to present this logical pattern in Pauli's works. It might be enlightening to start with the \textit{Handbook article}:

\begin{quote}
	It is the aim of all continuum theories to derive the atomic nature of electricity from the property that the differential equations expressing the physical laws have only a discrete number of solutions which are everywhere regular, static, and spherically symmetric...\\
	Furthermore, ... the continuum theories are forced to introduce special forces which keep the Coulomb repulsive forces in the interior of the electrical elementary particles in equilibrium. If we assume that these forces are \textit{electrical in nature}, we have to assign an absolute meaning to the four-vector potential... The other alternative, that the electrical elementary particles are held together by \textit{gravitational forces}, is however countered by a very weighty, empirical, argument. For one would expect, in such a case, that a simple numerical relation would exist between the gravitational mass of the electron and its charge. Actually, the relevant dimensionless number $e/m\sqrt{\kappa})$ ($\kappa=$ordinary gravitational constant) is of the order of $10^{20}$!  \\
	W. Pauli (1921) in \cite[p.205]{Pauli:58b}.
\end{quote}
The \enquote*{continuum theories}, as mentioned above, refer to A. Einstein, G. Mie, and H. Weyl developments on the couplings between gravity and electromagnetism. In Pauli's notation \cite[n.320 on p.163]{Pauli:58b}, the gravitational constant $\kappa$ corresponds to the Einstein's constant, namely $\kappa\equiv8\pi\,G_\newton/c^4$. 

As early as 1921, the idea of an \textit{adimensional} relation between the coupling constants is present in Pauli's analysis of gravity. Unlike Heisenberg, who later would adhere to a dimensional parameter characterizing the scope of fundamental physics (nowadays usually associated to the Planck scale), Pauli adopted another perspective, that coupling constants should follow from a common structure, characterized at a fundamental level by an adimensional quantity. It is not so surprising that Pauli would get involved with one of the few theories capable of to entail a constitutive relation between $e$ and $\kappa$, the Kaluza-Klein extension of General Relativity.

As well known, Theodor Kaluza \cite{Kaluza:21} introduced in 1921 a 5-dimensional relativistic spacetime as an alternative path towards the unification of gravity with Maxwell's electromagnetism. The line element of Kaluza's theory is given by
\begin{align}
	d\sigma = \sqrt{(dx^o + \beta \phi_\mu dx^\mu)^2 + g_{\mu\nu} dx^\mu dx^\nu}\,, \qquad \mu,\nu = 1,2,3,4
\end{align}
where $\{x^1,x^2,x^3,x^4\}$ correspond to the coordinates of the 4-dimensional Minkowski spacetime, $\phi_\mu$ is the 4-potential of Maxwell's equations, and $x^o$ is the 5th coordinate. In natural units, the parameter $\beta$ has dimension of length. The attempts to interpret the fifth dimension physically came five years later, independently, by H. Mandel \cite{Mandel:26,Mandel:27}, V. Fock \cite{Fock:26}, Einstein \cite{Einstein:27}, and O. Klein \cite{Klein:26a,Klein:26b,Klein:28}. 

In particular, Oskar Klein called the attention to the fact that, if $\beta$ is related to the square root of Einstein gravitational constant by 
\begin{align}
	\beta = \sqrt{2\kappa}\,,
\end{align}
and if $p^o$, the 5th component of the momentum of a particle, is proportional to the electric charge,
\begin{align}
	p^o = \frac{e}{\beta c}\,,
\end{align}
which also corresponds to an integer (positive or negative) multiple of a least quantum of action $h$,
\begin{align}
	p^o = \frac{N h}{l}
\end{align}
then, quoting Klein, \enquote{any electric particle will in the 5-dimensional representation be periodic functions of $x^o$, the periodicity introducing a fundamental length} given by (Eq. (8) in \cite{Klein:26b})
\begin{align}
	l_{\Klein} = 2\pi \frac{ \hbar c}{e}\sqrt{2 \kappa} \approx 0.8 \cdot 10^{-30} \si{\centi\meter}.
\end{align}

Pauli \cite{Pauli:33a,Pauli:33b} sought to bring up a less artificial explanation for the Kaluza-Klein program, by setting the projective spinor as $\Psi=\psi\, F^l$, where $\psi$ denotes the ordinary Dirac spinor, $F$ a real scalar, and $l$ a purely imaginary phase given by (Eq. (56) in \cite{Pauli:33b})
\begin{align}
	l_{\Pauli} = \frac{ie}{\hbar}\frac{1}{\sqrt{\kappa}}\frac{1}{r} =  \frac{2\pi i}{l_{\Klein}} \frac{\sqrt{2}}{r}.
\end{align} 
The number $r$ is set by the redefined electromagnetic fields in the 4-dimensional spacetime (Eq. (44) in \cite{Pauli:33a}),
\begin{align}
	X_{ij} = rf _{ij} = r\sqrt{\kappa} F_{ij}.
\end{align}
Note that the square root of Einstein's constant also appears in the description of the electromagnetic field as a factor of \enquote*{geometrization} of the classical electron in the presence of gravity. Pauli then arrived at the Dirac equation with a gravitational magnetic-moment coupling (Eq. (58) in \cite{Pauli:33b}) given by 
\begin{align}
	\mu = i \frac{r}{8} \sqrt{\kappa}.
\end{align}
For a detailed account on Pauli's scrutiny of Klein's early formulation, we shall refer to \cite[pp.260-270]{Enz}. 
While the Born-Infeld electrodynamics was received by Pauli as rather unsatisfactory, once it left undetermined a new parameter $b$ characterizing the maximal strength of the electromagnetic field (see Docs. [337] and [379] in \cite{Pauli:WB}), the Kaluza-Klein program was recognised as \enquote*{a \textit{general} method} for \enquote*{a \textit{logical unification} of the foundations of natural law} \cite[p.337]{Pauli:33b}. Once again, \enquote*{a general method for}, rather than \enquote*{a realization of}, as stressed by Pauli himself in the supplementary note 23 of the \textit{Handbook article} \cite{Pauli:58b}.

The very same concern with the electric charge is retaken by Pauli \cite{Pauli:55} in his contribution to the provocative volume \textit{Albert Einstein, Philosopher-Scientist} (1949). The concluding remarks of the article contains, as usual, what Pauli retains as the key problem to be addressed:

\begin{quote}
	Innerhalb der eigentlichen Physik sind wir uns bewu{\ss}t, da{\ss} der gegenw{\"a}rtige Bau der Quantenmechanik von seiner endg{\"u}ltigen Form nicht wur noch wert entfernt ist, sondern sogar Probleme ungel{\"o}st l{\"a}{\ss}t, mit denen sich Einstein schon viel fr{\"u}her befa{\ss}t hat. In seiner vorgehend erw{\"a}hnten Arbeit aus dem Jahre 1909 hebt er die Bedeutung von Jeans Bemerkung hervor, da{\ss} die elementare elektrische Ladung $e$ mit Hilfe der Lichtgeschwindigkeit $c$ die Konstante $e^2/c$ bestimmt, welche die gleiche Dimension hat wie das Wirkungsquantum $h$ (vomit er also auf die heute wohlbekannte Feinstrukturkonstante $2\pi e^2/hc$ zielt). Er betonte \enquote{da{\ss} das (elektrische) Elementarquantum $e$ ein Fremdling ist in der Maxwell-Lorentzschen Elektrodynamik}, und gab der Hoffnung Ausdruck, \enquote{da{\ss} die gleiche Modifikation der Theorie, welche das Elementarquantum $e$ als Konsequenz enhalten wird}. Die Umkehrung dieser Aussage hat sich sicherlich als unzutreffend herausgestellt, indem die neue Quantentheorie der Strahlung und Materie den Wert der elektrischen Elementarladung nicht als Konsequenz enth{\"a}lt, so da{\ss} diese auch in der Quantenmechanik ein Fremdling geblieben ist.\footnote{\enquote{Inside physics in the proper sense we are well aware that the present form of quantum mechanics is far from anything final, but, on the contrary, leaves problems open which Einstein considered long ago. In his previously cited paper of 1909, [Einstein] stresses the importance of Jean's remark that the elementary electric charge $e$, with the help of the velocity of light $c$, determines the constant $e^2/c$ of the same dimension as the quantum of action $h$ (thus aiming at the now well known fine structure constant $2\pi e^2/hc$). He recalled \enquote{that the elementary quantum of electricity $e$ is a stranger in Maxwell-Lorentz' electrodynamics} and expressed the hope that \enquote{the same modification of the theory which will contain the elementary quantum $e$ as a consequence, will also have as a consequence the quantum theory of radiation}. The reverse certainly turned out to be not true, since the new quantum theory of matter and radiation does not have the value of the elementary electric charge as a consequence, which is still a stranger in quantum mechanics, too.} [Enz translation.]}\\
	W. Pauli (1949) in \cite[pp.81-82]{Pauli:55}. 
\end{quote}

The synthesis given by Pauli reads: any physical theory should be capable of entailing its own coupling constants, rather than being supplemented by it. Only then one would be able to explain its attractive or repulsive nature, as well as its scale of range, and limits of validity hence.
This is a very rare point of convergence between Pauli and Einstein. They both agreed on the necessity of deducing the coupling constants from the main hypotheses of the theory. In fact, as Einstein explicitly asserts in his \enquote*{Reply}, \enquote{Die Maxwellsche Theorie des elektrischen Feldes blieb ein Torso}\footnote{\enquote{Maxwell's theory of the electric field remained a torso}.} \cite[p.501]{Einstein:49}. 

Regarding the gravitational constant, Pauli stated its \textit{adhocness} in 1921:

\begin{quote}
	The general theory of relativity, therefore, does not provide a physical interpretation for the sign (gravitational attraction, and not repulsion) and numerical value of the gravitational constant, but takes these data from experiment.\\
	W. Pauli (1921) \cite[p.163]{Pauli:58}.
\end{quote} 

This remark reappears in 1934, as we shall describe in the next section.
While the empirical content of Einstein's constant was crucial for Pauli since the \textit{Handbook article} of 1921, Fermi's constant drew Pauli's attention specially after the fall of parity in 1957.
For an emergent unifying scheme would be more likely to achieve such a disposition to a fundamental relation between the coupling constants. 

\begin{quote}
	A point now appears to have been reached when the physics of the neutrino merges with the more general physics of elementary particles. Nowadays we still describe each of these particles by its own field and each type of interaction by its own coupling constants.\\
	What, for example, is the significance of the small numerical value of the constant of the \textit{Fermi} interaction, of the dimension of a cross-section, compared with other cross-sections? The next step, the suppression of the phenomenological physics of individual fields and coupling constants in favour of a unified conception is likely to be much more difficult than what has so far been achieved.\\
	W. Pauli (1958) in \cite[p.217]{Pauli:58}.
\end{quote}

Among \enquote*{what has so far been achieved}, the 5-dimensional Kaluza-Klein theory played a special part in Pauli's interest. One shall recall that in 1953, the Kaluza-Klein program would be retaken by Pauli from a renewed perspective. There, he recognized in the work by A. Pais \cite{Pais:53} on isotopic spin in the $\omega-$space, the possibility of achieving the meson-nucleon coupling by enlarging the \textit{internal} group of relativistic invariance of Dirac's theory. Once again, Pauli considered as \enquote{the main problem hereby ... the proper incorporation of the coupling constant into the group} \cite{Pauli:53}. In a very unique attempt, Pauli tried to give form to a theory embracing
\begin{itemize}
	\item[i.] the $\omega$-space of Pais \cite{Pais:53};
	
	\item[ii.] the Dirac equation in Riemannian geometry, in the lines of Schr{\"o}dinger \cite{Schrodinger:32} and Bargmann \cite{Bargmann:32};
	
	\item[iii.] extended gauge transformations in analogy to the electromagnetic potentials in Dirac's theory;
	
	\item[iv.] the Kaluza-Klein extension of General Relativity \cite{Pauli:33a,Pauli:33b}.
\end{itemize}

The sketched synthesis achieved by Pauli was, as stated by Straumann \cite{Straumann:00,Straumann:20}, a 6-dimensional non-Abelian Kaluza-Klein theory, with manifold structure given by the product $M\times S^2$, where the total metric contains the spacetime metric $g$, the metric on the 2-sphere, and three Killing fields $A^a_\mu$ (although not recognized by the author as such). Also, Straumann explains that Pauli \enquote{determines the transformation behavior of $A^a_\mu$ under the group [$(x,y)\longrightarrow x,R(x)\cdot y$] and finds in matrix notation what [Pauli] calls the \enquote*{generalization of the gauge group}} (Eq. (5) in \cite{Straumann:00}): 
\begin{align}
A_\mu \longrightarrow R^{-1} A_\mu R + R^{-1} \partial_\mu R. 
\end{align} 

The fragments of Pauli's formulation were collected from his letters to Pais (dated July and December 1953, Docs. [1595] and [1682] in \cite{Pauli:WB}, respectively) and published in \cite{ORaifeartaigh}. The only integral exposition was given in the seminar notes by Paolo Gulmanelli \cite{Gulmanelli}, who worked with Pauli at the ETH Z{\"u}rich from November 1953 until September 1954 \cite[p.481]{Enz}. Quoting Gulmanelli's letter (1984) to Enz, partially reproduced in \cite[p.482]{Enz}, the idea of a non-Abelian Kaluza-Klein framework was \enquote{thrown into the basket} mainly due to two consequences: 

\begin{enumerate}
	\item[C1.] \enquote{the \enquote*{gauge} field had to be vectorial (plus a scalar or pseudoscalar component at the price of very artificial hypothesis)};
	
	\item[C2.] \enquote{the mass terms are \textit{bound} to be identically zero}.   
\end{enumerate}

However, the very fact that Pauli was dealing with a more general framework that is intrinsically non-Abelian does not rely solely upon the Kaluza-Klein sector. Rather, it is directly related (in the author's view) to the Schr{\"o}dinger-Bargmann formulation of the Dirac equation for arbitrary Lorentzian manifolds, and more specifically, to the Clifford compatible connection introduced by V. Fock \cite{Fock:29} back in 1929. In Pauli's notation, it reads [Eq.(III) in \cite{Gulmanelli}]
\begin{align}\label{Eq.Fock29}
	[\Lambda_j  \,, \gamma_k]= \frac{\partial \gamma_k}{\partial x^j} - \Gamma^l_{jk}\,\gamma_l \,,  
\end{align}
where the Latin indices, running from 1 to 4, are the spacetime indices, $\Gamma^l_{jk}$ denotes the Christofell symbols, and $\gamma_j$ are the Dirac matrices of the associated Clifford algebra. In the fibre bundle language \cite{Tolksdorf:01}, the Fock coefficients $\Lambda_\mu$ correspond to a connection on the Clifford module bundle $(\mathscr{E}, \gamma)$ that is compatible with the Clifford action $\gamma$, and the Eq. (\ref{Eq.Fock29}) reads\footnote{I am thankful to J{\"u}rgen Tolksdorf for clarifying that point to me.}
\begin{align}
	[\nabla^{\mathscr{E}}_{X}\,, \gamma(a)] = \gamma( \nabla^{Cl}_{X} a)\,, \qquad \forall \,X\in \Gamma(TM)\,,\; a\in \Gamma(Cl(M))\,.
\end{align}

This (Clifford) connection satisfy, correctly, internal transformations of non-Abelian type induced by the similarity transformations of the associated Clifford algebra. This argument was implicitly registred by Gulmanelli in \cite{Gulmanelli} (see also \cite{Hartmann23a}).

But no attempt at an enlarged picture of elementary particles would make Pauli's view more explicit than Heisenberg's program of a nonlinear spinor field theory (NSFT), which raised structural questions in the formulation of Quantum Mechanics combined with Special Relativity. The indefinite metric problem aside, Pauli and Heisenberg discussed qualitatively in the Unpublished Preprint of 1958 \cite{Pauli-Heisenberg} three key problems that would shape the construction of the NSFT (and potentially reshape QFT): 
\begin{enumerate}
	\item[($P_1$)] How to quantize nonlinear (i.e. self-interacting) spinor fields?
	
	\item[($P_2$)] How to give mass to the elementary particles?
	
	\item[($P_3$)] How to deduce the coupling constants from the NSFT? 
\end{enumerate}
All the three points are detailed by D{\"u}rr in \cite[Series B-1, pp.325-334]{Heisenberg:GW}, and Enz in \cite[pp.523-533]{Enz}. What is relevant here is to extract Pauli's view on the formulation of a fundamental theory, as claimed by Heisenberg. The quantization problem of NSFT was addressed with the group of canonical transformations found by Pauli-G{\"u}rsey (Eqs. (I) in \cite{Pauli-Heisenberg})
\begin{align}
	\psi' = a\psi + b\gamma_{5} \psi^c = a\psi + b\gamma_{5} C^{-1} \overline{\psi} \,,\quad 
	\overline{\psi}' = a^{\ast} \overline{\psi} - b^{\ast} \overline{(\psi^c)} \gamma_{5} = a^{\ast} \overline{\psi} + b^{\ast}\psi C\gamma_{5}\,,
\end{align}
with $\abs{a}^2 + \abs{b}^2 =1$, and Touschek (Eqs. (II) in \cite{Pauli-Heisenberg})
\begin{align}
	\psi' = e^{i\alpha\gamma_{5}} \psi \,\quad 
	\overline{\psi}' = \overline{\psi} e^{i\alpha\gamma_{5}}.
\end{align}
In the authors notation, $\psi^c = C^{-1}\overline{\psi}$, $\overline{\psi}\equiv\psi^{\ast}\gamma_4$ and $C$ is a unitary matrix set by (Eq. (6) in \cite{Pauli-Heisenberg})
\begin{align}
	C\gamma_\mu C^{-1} = - \tensor{\gamma}{_\mu^{T}}, \quad C\gamma_5 C^{-1} = \tensor{\gamma}{_5^{T}}, \quad C^{T} = -C.
\end{align}
From the full group constituted by (I) and (II), it follows the obstruction of a mass term in the Lagrangian; the selection, among all five Lorentz invariants of Dirac theory, of the axial current self-coupling; and the doubling of the Dirac adjoint. The resulting Lagrangian has the form (Eq.(11) in \cite{Pauli-Heisenberg}) 
\begin{align}\label{NSFT-Lagrangian}
	L = \overline{\psi} \gamma^{\nu} \partial_{\nu} \psi \pm l^2 (\overline{\psi}\gamma_\mu \gamma_5\psi)^2.
\end{align}
The program as envisaged by Heisenberg and Pauli is summarised in the following sentences:
\begin{quote}
	Since $L$ is now invariant under groups (I) and (II), a quantum theory based upon (\ref{NSFT-Lagrangian}) should be able to explain the existence of the two quantum numbers for [electric] charge and baryonic charge, and of the isotopic spin. \\
	In constructing this quantum theory it will be possible to give a precise mathematical meaning to the three approximations, which are usually distinguished by the terms strong, electromagnetic and weak interactions. It will, however, not be possible to introduce any arbitrary constants into the theory.\\
	W. Heisenberg and W. Pauli (1958), in \cite{Pauli-Heisenberg}, p.339.
\end{quote}
In the rest of the Preprint \cite{Pauli-Heisenberg}, Heisenberg and Pauli elaborate how the three interactions could follow from the NSFT, how the masses of the particles would be related to a nontrivial vacuum, and how to calculate an approximate value for the fine structure constant. 

As well known, Pauli withdrew his participation as co-author of the publication, being the reasons mainly attributed to his rejection of the vacuum degeneracy, not to mention his personal relation with Heisenberg. A substantially reviewed version of \cite{Pauli-Heisenberg} was further elaborated by Heisenberg in collaboration with D{\"u}rr, Mitter, Schlieder, and Yamazaki \cite{Heisenberg-Durr}. On the impacts of Heisenberg's program in the formulation of the SGW model and supersymmetry, see, for instance, Weinberg \cite{Weinberg:80a},  Shifman \cite{Shifman}, and Nambu \cite{Nambu}.  

Moreover, it should be mentioned that the claim \cite[p.7]{Sabine} that \enquote{Heisenberg was very worried about the non-renormalizability of Fermi's theory of $\beta$-decay}, already in 1936, stand in need of a more careful analysis. For renormalization as a method in field theory only arises in the late 1940s \cite{Cassidy:81}. Yet, Heisenberg (as Dirac, Schr{\"o}dinger, Wheeler, \textit{and Pauli} \cite{Pauli:53}; also Doc. [1558] in \cite{Pauli:WB}) never placed renormalizability as a serious requirement to any field theory; otherwise it hardly would make sense Heisenberg dedicate his last three decades to a perturbatively non-renormalizable spinor field theory. Regarding the quantization of the nonlinear spinor field in the 1950s, Heisenberg was ready to make structural changes in Quantum Mechanics:

\begin{quote}
	... we can divide all possible interactions in two types: one type can be renormalized and shows what can be called weak interaction; the other type has what we may call strong interaction, and for strong interactions this process does not work. This interaction here [$l^2 \psi(\psi^{+}\psi) $, $\psi^{+} \equiv\psi^\dagger\gamma^o$], however, belongs to the strong interaction-type, and regardless of what kind of nonlinear wave equation we would write for spinor waves, we would always get the strong-interaction type, which cannot be renormalized. Therefore, we have to invent a new scheme of quantization. \\
	W. Heisenberg (1955) \cite{Heisenberg:GW}, Series B-1, p.537.
\end{quote}

As also explained by D{\"u}rr \cite[Series A-3, pp.136-137]{Heisenberg:GW}, the correct argument is more likely to occur the other way round: at the limits of validity of Quantum Mechanics, whose breakdown would be measured by a characteristic length scale, a new theory would face strong interactions type, and would be nonrenormalizable by definition. Unlike Pauli \cite[pp.315-317]{Enz}, Heisenberg saw renormalizable theories as the low energy, hence phenomenological, approximations of (unknown) fundamental ones containing a universal length parameter. This might give some clue on Pauli's reluctance in associate the square root of the gravitational constant with Fermi constant, as well as his later withdraw of publishing the 1958 Preprint \cite{Pauli-Heisenberg}.

The growing acceptance of perturbative renormalizability as a criteria for  QFTs only became consensual in the 1970s. The quotations above suggest that Pauli had a remarkably different perspective than widespread on the structure and development of physical theories: that deducibility is a desirable property of any consistent research program in theoretical physics. In Pauli's view, any description of a particular field would be nothing but phenomenological, meaning not only the partial or provisional status of any physical theory, but also incapable of deducing its coupling constants \textemdash and that precisely is the reason why unification echoed without barriers. 

However, what characterized every program of unification since the late 1920s was the role of gravity in the orchestration of matter. While Einstein, Weyl, Schr{\"o}dinger, O. Klein, Dirac, Fock, Ivanenko, and Bargmann, to name but a few, suggested different paths towards a consistent description of the electric charge and the gravitational field, Heisenberg aimed at a fundamental picture of elementary particles without gravity. Bohr envisaged, in a more radical way, matter as quantum actions of the gravitational field, and resisted (at least until 1936) to the existence of the neutrino by claiming the violation of energy conservation. But Pauli, quite distinctively and in the opposite direction of Einstein's \cite{Einstein:19}, considered the picture where gravity could be an emergent phenomenon of matter fields as early as 1934.

This brief account on Pauli's approach of the coupling constants in physics might be helpful to place the importance of the SqRC.

\section{Pauli's conjecture}

In November 1934, Pauli \cite{Pauli:36b} attended the Philosophical Society meeting in Z{\"u}rich with an appraisal on the current situation of theoretical physics. There, Pauli examined \enquote{the role of three universal constants of nature $-$ $c$ the velocity of light \textit{in vacuo}, $\kappa$ the constant of gravitation and $h$ Planck's quantum of action}. Special emphasis was given to the conservation law of the electric charge, which \enquote{has not yet found its appropriate place beside the constants $c$, $h$ and $\kappa$}.

It seems worth mentioning that a similar dimensional analysis of the relation between $e$, $c$, $h$, and $\chi$ (the now called Newton's constant, $G_\newton$ in our notation) was made back in 1928 by Gamow, Ivanenko and Landau \cite{gil28}, where the impossibility of a well posed length scale in terms of $e$, $c$, and $h$ appears to be linked to the fact that QED, as well as \enquote{a nonquantum electron in the general theory of relativity} are incomplete systems. In other words, the dimensional analysis as discussed in the early days of QED was not restricted to the necessity of introducing regulators when dealing with UV divergences entailed by the theory. Rather, it was seen as related to the own shaping of every physical theory, being it classical or quantum, continuous or discrete, statistical or not.

In the absence of such a scale entailed by the theory, as is the case of Maxwell's theory, its limits of validity would be fixed by an \textit{ad hoc} length characterizing, ideally, the transition from the continuous to the discrete domain of elementary particles. Dirac \cite{BSC-DIR-291209t}, Bohr \cite{BSC-DIR-292312f}, and Heisenberg \cite{Heisenberg:30} agreed that a new departure from quantum mechanics in the late 1929 would be quite premature in a context where even physical principles like Lorentz invariance and energy conservation were in dispute.

\begin{quote}
	Insbesondere ist die Aussage, da{\ss} eine kleinste L{\"a}nge existiert, nicht mehr relativistisch invariant und man sicht keinen Weg, die Forderung der relativistischen Invarianz mit der grunds{\"a}tzlichen Einf{\"u}hrung einer kleinsten L{\"a}nge in Einklang zu bringen.\\
	Er erscheint also einstweilen richtiger, die L{\"a}nge $r_o$ \textit{nicht} in die Grundlagen der Theorie einzuf{\"u}hren, sondern an der relativistischen Invarianz festzuhalten.\footnote{\enquote{In particular, the statement that a minimum length exists is no longer relativistically invariant, and one sees no way to reconcile the requirement of relativistic invariance with the fundamental introduction of a minimum length. For the time being it seems more correct \textit{not} to introduce the length $r_o$ into the fundamentals of the theory, but to stick to the relativistic invariance.} [The author's translation.]}\\
	W. Heisenberg (1930) in \cite[p.5]{Heisenberg:30}.
\end{quote} 

Although Bohr's objections to the law of energy conservation have been extensively examined in the literature \cite{Jensen:00,Kragh:17}, its impacts on the development of theoretical physics seems, to us, not yet fully explained. According to Pauli \cite[p.202]{Pauli:58}, \enquote{it was not until 1936 that [Bohr] completely accepted the validity of the energy law in beta decay and the neutrino}. Two years earlier, though, Bohr wrote to Pauli: 

\begin{quote}
	Det gl{\ae}dede mig ogsaa, at Du forstod Grundstemningen i mine Slutbem{\ae}rkninger om Energibevarelsen. Jeg er dog siden blevet mere skeptisk med Hensyn til det Haab, som implicit ligger i disse Bem{\ae}rkninger, nemlig at benytte Gravitationsteorien til en Korrespondensudledning af Loven for $\beta$-Straaleemissionen. Tanken var den, at en Neutrino, for hvilken man antager en Hvilemasse $0$, vel ikke kan v{\ae}re andet end en Gravitationsb{\o}lge med passende Kvantisering. Jeg har imidlertid overbevist mig om, at Gravitationskonstanten er altfor lille til at kunne berettige en saadan Opfattelse og [er] derfor fuldt forberedt paa, at vi her virkelig har et nyt Atomartr{\ae} for os, der kunde v{\ae}re ensbetydende med Neutrinoens reale Eksistens.\footnote{\enquote{I was also pleased that you understood the basic attitude of my concluding remarks about energy conservation. Since then, however, I have become more skeptical with respect to the implicit intention of these remarks, namely to use the theory of gravitation for a corresponding derivation of the law of $\beta$-decay. The idea was that a neutrino, for which one assumes a zero rest mass, can be nothing else than a gravitational wave with suitable quantization. However, I have convinced myself that the gravitational constant is far too small to be able to justify such a view, and [I am] therefore fully prepared to accept that we have here a really new atomic fact before us, which could be equivalent to the real existence of the neutrino.} [The English translation was made with the help of DeepL. I am thankful to Erhard Scholz for this tip.]} 
	\\
	Letter from N. Bohr to W. Pauli (15 March 1934), Doc. [366] in \cite{Pauli:WB}.   
\end{quote}

To what extent Bohr's objection to the neutrino's existence was the seed of a new \textit{Gedanken} for Pauli's sharp intuition is left to further research. For now, the key fact to our analysis is that Pauli (and perhaps Fermi, cf. the comments on Docs. [348] and [351] in \cite{Pauli:WB}; we also refer to \cite{Kragh:16}) objectively considered the possibility, raised by Bohr, of a deeper connection between the $\beta$-decay nuclear processes and gravity. 

Back to the 1934 lecture, Pauli concluded his appraisal sketching out the present difficulties in to explain both the sign of $\kappa$ within GR and the $\beta$-decay processes, whose description was requiring a new coupling constant. It is worth quoting the argument in full:          

\begin{quote}
	We cannot here enter into a general discussion of the unsolved problems of nuclear physics; we may however add one further remark in this connection. There are several indications that the phenomenon of so-called $\beta$-radioactivity i.e., the spontaneous emission of electrons by atomic nuclei \textemdash as well as the related only recently discovered phenomenon of artificially induced positron radioactivity\textemdash  bears witness to a deeper level, so to speak, of physical reality, than the other empirically known phenomena of nuclear physics. For these phenomena appear, according to recent theories, to be governed by a further constant of nature, which cannot be directly reduced to the usual constants of atomic physics. In this connection it is of interest to point out that present-day classical field theories, including the relativistic theory of gravitation, do not give a satisfactory interpretation of the essentially \textit{positive} character of the constant $\kappa$, which is responsible for the fact that gravitation manifests itself as an attraction and not a repulsion of gravitating masses. Such an interpretation could consist only in the reduction of the constant $\kappa$ to the \textit{square} of another constant of nature. This suggests looking for phenomena in which the square root of the constant $\kappa$ plays a part. While hitherto it has been regarded as almost certain that gravitational phenomena play practically no part in nuclear physics, it now appears that the possibility that the phenomena of $\beta$-radioactivity might be connected with the square root of $\kappa$ can no longer be rejected out of hand. It must however be left to the future to decide whether or not this hypothesis is appropriate.\\
	W. Pauli in \cite{Pauli:36b}, pp.104-105; italics as in the original.
\end{quote}

Despite of its loose conception, what makes Pauli's argument very unique is the situation in which the attractive character of the gravitational constant is outlined: at the frontiers of nuclear physics. The \enquote{another constant of nature} is the key piece of Pauli's reasoning, and was interpreted in a brief communication by Gleb Wataghin \cite{Wataghin:36c}, regarding the neutrino theory of light and the quantization of gravity, as corresponding to Fermi's constant:  

\begin{quote}
	Ci sembra che si arriverebbe ad una notevole semplificazione della teoria della gravitazione ammettendo che gli stessi neutrini sono responsabili delle azioni gravitazionali. Infatti \`e possibile applicare la teoria di Jordan (che permette di ottenere la statistica di Bose per i quanti di gravitazione dalla statistica di Fermi per i neutrini) per sostituire in ogni caso l'azione di un quanto gravitazionale con quella di una coppia di neutrini. In questo modo \enquote{il mare dei neutrini con energia negativa} costituirebbe una nuova specie di etere, che determina le geodetiche dell'universo e permette di distinguere localmente i sistemi inerziali da quelli accelerati.\footnote{\enquote{It seems that one could achieve a remarkable simplification of the theory of gravitation by accepting that the same neutrinos are responsible for the gravitational action. Indeed, it is possible to apply the theory of Jordan (that allows one to obtain Bose's statistics for the quanta of gravitation from Fermi's statistics for the neutrinos) to substitute, in every case, the action of a gravitational quantum by a pair of neutrinos. In this way, \enquote*{the sea of neutrinos with negative energy} would constitute a new kind of ether that determines the geodetics of the universe, and allows one to distinguish locally between inertial and accelerated systems. This point of view agrees with the idea expressed by W. Pauli on the existence of a relation between the square root of the gravitational constant $k$ and the new constant $g$ introduced by Fermi in the theory of $\beta$ rays.} [The author's translation.]}
	\\
	G. Wataghin (1936) \cite{Wataghin:36c}. 
\end{quote}
For a further overview of Wataghin's contributions to the early discussions on the quantization of gravity, we refer to Hagar \cite{Hagar:14} and Rossi \cite{Rossi:15}.  

Beside Wataghin, Pascual Jordan briefly mentioned in 1938 a possible empirical relation between the gravitational and Fermi constants:
\begin{quote}
	Es ist n{\"a}mlich nicht ausgeschlossen \textemdash man wei{\ss} freilich nichts Sicheres dar{\"u}ber \textemdash, da{\ss} die f{\"u}r den $\beta-$Zerfall ma{\ss}gebende \enquote{Fermische Konstante} mit der Gravitationskonstanten in Verbindung steht, sich dann also zugleich mit dieser {\"a}ndern m{\"u}{\ss}te.\footnote{It cannot be ruled out \textemdash although, of course, nothing is certain\textemdash that the \enquote{Fermi constant}, which governs $\beta-$decay, is linked to the gravitational constant, and would therefore have to change in tandem with it. [The author's translation.]}\\
	P. Jordan (1938) in \cite{Jordan:38}.
\end{quote}

There, Jordan was mainly interested in discussing how Dirac's hypothesis on the variation of coupling parameters could play a role in cosmological models with matter creation (see also \cite{Dubois}).

To us, the emphasis should rely on this: the unknown coupling interaction expected to be proportional to the square root of the gravitational constant was, according to Pauli, \textit{not} necessarily the Fermi's one. In fact, Pauli stated already in 1936, from an analysis of the Fermi length $l_\Fermi = \sqrt{G_\fermi/\hbar c}$ in a lattice description of the field, that \enquote{one would consider Fermi theory as being refuted} \cite[pp.315-316]{Enz}.  

Later in 1957, a couple of days after receiving the results of Madame Wu's experiments on parity violation by $\beta$-decay processes, Pauli recalls, in a letter to Victor Weisskopf, his early hypothesis:

\begin{quote}
	Incidentally, I have published a remark in 1936 (in a somewhat hidden place) that perhaps the constant of the Fermi interactions could be proportional to the \textit{square root of the gravitational constant}. No method exists to confirm or disprove such a conjecture. However, I think that one should \textit{also} keep in mind the possibility that \textit{a still unknown field} plays a role here. That this is just the case for the weak interactions may have its special reasons which ought to be connected with the unknown physical nature of the fields. Many questions, no answers!\\
	Letter from W. Pauli to V. Weisskopf (Z{\"u}rich, 27/28 January 1957), Doc. [2476] in \cite{Pauli:WB}.   
\end{quote} 
Beside, Bohr's objections were still fresh to Pauli:

\begin{quote}
	I am now fain to apply \textit{Bohr}'s warning, mentioned earlier, that in the case of weak interactions (as they are called nowadays) one must \enquote{be prepared for surprises}, to the violation of $C$- and $P$-symmetries separately. While his special idea, which he abandoned later, of a violation of the energy law in these interactions would have concerned the \textit{continuous} group of translations in space and time (contained in the inhomogeneous Lorentz group); our actual surprise, however, is with reference to the lowering of symmetry in the \textit{discrete} groups of reflections in the case of weak interactions. \\
	W. Pauli (1957/8) in \cite{Pauli:58}, p.212.
\end{quote}

So far, these are the only explicit remarks made by Pauli on the SqRC. In the following, we present some additional comments regarding the coupling between gravity and weak interactions.

\section{Concluding remarks}

After the refutation of parity conservation by neutrinos and muons in 1957, the possibility of a unified framework of gravity with weak nuclear interactions (in the sense of both, Fermi's contact interaction \cite{Fermi:34a}, and the weak $V$--$A$ current interaction \cite{Sudarshan,Feynman}) was ventured without gathering a systematic treatment as the electro-weak coupling received. For different reasons and targets, it appeared almost as a curiosity issue in conference talks (see, for instance, Feynman's \enquote*{Critical comments} and Rosenfeld remarks at the 1957 Chapel Hill Conference \cite[p.276]{DeWitt}), in correspondences (as the exchanges between Hans-J{\"u}rgen Treder\footnote{The author became aware of Treder's works on Pauli conjecture after an unexpected hint in \cite[p.110]{Popper:Suche}. There, Popper state that \enquote{Pauli's speculations on the connections between neutrinos and gravity have been taken up again (\dots)}. In the 1970s, Treder  exchanged with Popper some of his publications, where the gravito-weak coupling appears to be a point of attraction (see, for instance, Treder's letter addressed to Popper, September 19, 1974 \cite{KPA}). It is possible, although, that Popper was acquainted with the SqRC since, at least, his meeting with Pauli in the late 1940s, cf. \textit{Unended Quest}, p. 146 (Routledge, London, 2002). }  and Karl Popper \cite{KPA}), as well as in a wide range of published papers that do not talk to each other. We have devoted this section to comment on just a few of these perspectives, whilst a more comprehensive analysis is left for a forthcoming work.

One of the most iconic voices to instigate the search for gravito-weak couplings in the late 1950s was J. A. Wheeler \cite{Brill-Wheeler,Wheeler:59}. One might recall that within his geometrodynamics program, Wheeler stated the problem of reducing the neutrino to the metric field, also known in the literature as the Rainich problem for neutrinos \cite{Inomata65}. 

In 1963, during the discussion session after Heisenberg's contribution to the conference dedicated to the Fiftieth Anniversary of Niels Bohr's First Papers on Atomic Constitutions, Wheeler described the  \enquote{very large numbers of nucleons} and its role on the stability of the sun as the problem that \enquote{poses issues that I at any rate don't have the faintest idea how we are going to approach}. After a brief digression on the theme, Wheeler concludes:

\begin{quote}
	Therefore I would suppose that we don't have really to go to the realm of unbelievable energies, or unbelievable extensions in space and issues of cosmology: really on the very modest scale of a star we are at the border line of quite a new issue in physics, where we shall have to be prepared for quite new concepts. I wonder whether you have any comments on this border line area between elementary particle physics and gravitation physics.\\
	J. A. Wheeler (1963) in \cite{Heisenberg:GW}, Series B-1, pp.629-630.
\end{quote}
Here is Heisenberg's reply:  
\begin{quote}
	No real opinion of my own. I remember, I should say with pleasure, the idea that gravitation could possibly be connected with the weak interactions in a similar way as on the other hand weak interactions may be connected with the electromagnetic ones, so that the square of the electromagnetic coupling constant could roughly be the weak coupling constant and the square of the weak coupling constant would be the gravitational coupling constant. I remember that there have been some papers in the early years; have you, Dirac, not written about these problems once? Ah, it was Gamow and Teller. Yes, well, but I am not very familiar with these ideas, and I find it simply too early in the present state to think about these problems; but some day these problems will certainly come up again.\\
	W. Heisenberg (1963) in \cite{Heisenberg:GW}, Series B-1, p.630. 
\end{quote}
The evidence for such a glimpse (suggested by Heisenberg himself or someone else from the audience, among which Casimir, Dirac, Kronig, Pais, Rabi, and Weisskopf directly intervened in the discussion) on the Gamow-Teller part in the SqRC is still lacking. Yet, it is not totally unfeasible that Gamow may have contributed to this topic. One shall notice that the square root of Newton's constant appears, in Gamow's paper co-authored with D. Ivanenko and L. Landau \cite{gil28}, as proportional to the ratio between the charge and the mass of the electron (in CGS units), the same relation found by Pauli in the \textit{Handbook article} \cite[p.205]{Pauli:58b}, as quoted in the previous section. Although few information is given in Okun's reviews \cite{Okun:91,Okun:02} on the availability of the GIL-paper outside the Russian community, there is evidence \cite{BSC-DIR-291126t} of Gamow's exchanges with Bohr and Dirac as early as 1929.


It is worth also mentioning that the geometrodynamics program did not run without opposition. We indicate here at least two fronts in different directions: the works by H.-J. Treder \cite{Treder:75,Treder:76,Treder:87}, that claim a more balanced view between geometric and algebraic features of General Relativity, and the works by J. B. Hartle, M. Novello and others \cite{Hartle,Novello-Rotelli:72,Novello-Ligia:85,nov89}, that examine the question on how (and why) the weak interactions could contribute to the formation and evolution of the universe on large scales.

More recently, M. Novello proposed another direction towards the gravito-weak coupling \cite{nov07,novhart21a} based on his recollections of his private conversations, in the early seventies, with J.-M. Jauch and E. St{\"u}ckelberg, both connected to Pauli at the ETH Z{\"u}rich (the first as student in the 1933-1938 period, the second as \textit{Privatdozent} as of late 1933, cf. Wanders in \cite{Stuck:Papers}; see also \cite{Enz}).

According to Novello, the argument as reconstructed by Jauch and St{\"u}ckelberg relies upon the physical and dimensional features of the relation between the Planck and Fermi scales:
\begin{enumerate}
	\item[i.] the magnitude of the Fermi length ${l}_{\Fermi}$ corresponds to the square root of the Planck length ${l}_{\Planck}$, 
	\begin{align}
	\mathring{l}_{\Fermi} \approx \sqrt{ \mathring{l}_{\Planck} } \approx 10^{-16} \,,
	\end{align}
	where $\mathring{l} \equiv l\cdot \si{cm}^{-1}$;
	\item[ii.] Fermi's $G_\fermi$ and Newton's $G_\newton$ constants share the highest degree of universality among the coupling constants of physics, since only gluons do not couple weakly;
	\item[iii.] in natural units ($c=\hbar=1$), $G_\fermi$ and $G_\newton$ have dimension of length squared,
		\begin{align}
		[G_\fermi] = [G_\newton] = \Length^2 .
		\end{align}
	
\end{enumerate}	

While properties (i.) and (ii.) are markedly empirical, property (iii.) is directly implicated by the dynamical variables of Einstein's and Fermi's Lagrangians. (Curiously, T. D. Lee \cite{Lee:01} asserts that $G_\fermi$ was inspired by Newton's constant.)  

To Pauli \cite{Pauli:56} though, the gravitational constant, as well as the energy-momentum tensor, are admittedly the \enquote{phenomenological constituents of GR} (rather than fundamental, as sometimes stated in our days). In this way, it is important to stress that the operational relation between the Planck and Fermi scales changes significantly the character of the SqRC. Any formulation that takes the coupling constants as a starting point would be, in Pauli's view, \textit{ad hoc}, or phenomenological at least. 

Although the Planck scale has an eminent position in quantum approaches to gravity, its relation to Fermi scale scarcely play any role in the deductive structure of new models. The Fermi length $l_\Fermi$ was introduced by Ivanenko and Sokolow \cite{Ivanenko-Sokolow} in 1936 as a typical radius of heavy particles (protons and neutrons). Its \textit{ad hoc} status is slightly different from the Planck scale. For it is constructed with the three constants $-$ $c$, $\hbar$, and $G_\fermi$ $-$ present in Fermi's Lagrangian, while no consistently testable theory relating $c$, $\hbar$, and $G_\newton$ is yet known.



From a more empirical analysis, the relationship between Newton's and Fermi's constant has been analysed by R. Onofrio in order to seek a explanation for parity violations in weak interactions  \cite{Onofrio:13a,Onofrio:13b,Onofrio:14}. In particular, let us consider
the Fermi scale defined by
\begin{align}\label{Fermi-scale}
l_{F} := \left(\frac{ G_\fermi}{\hbar c}\right)^{1/2} , \; 
m_{F} = \left(\frac{ \hbar^3 }{c G_\fermi}\right)^{1/2}, \; 
t_{F} = \left(\frac{ G_\fermi}{\hbar c^3}\right)^{1/2} , \;
\theta_F = \left(\frac{ \hbar^3 c^3}{G_\fermi k_B^2}\right)^{1/2} .
\end{align}
Then, one shall note that the ratio $s_{\Fermi}/s_{\Planck}$ generates an adimensional characteristic value given by
\begin{align}\label{Planck-Fermi.ratio}
\frac{l_F}{l_P} = \frac{m_P}{m_F} = \frac{t_F}{t_P} = \frac{\theta_P}{\theta_F}  = \frac{c}{\hbar} \left(\frac{ G_\fermi}{G_\newton}\right)^{1/2} =:\sqrt{\xi} \simeq \sqrt{1.738 \cdot 10^{33}}\,.
\end{align}
Then, following the suggestion made by R. Onofrio \cite{Onofrio:13a}, the renormalization of $G_\newton$ by reabsorbing $\xi$ into $\tilde{G}_\newton$, so that
\begin{align}
\tilde{G}_\newton := \sqrt{2}\,\xi\,G_\newton = 2.458\cdot 10^{33} G_\newton
\end{align}
would imply that, at subnuclear distances, $l_{\Planck} \approx_{\text{eff}} l_{\Fermi}$. Qualitatively, it makes explicit the phenomenological aspect of gravity (in Pauli's sense) as described by GR. For more arguments on this road, we refer to \cite{Onofrio:24,Onofrio:25,Onofrio:26}. 

Among the possibilities to make further advances on the gravito-weak conjecture, there is one of special interest, where the physical spacetime is kept a 4-dimensional, Lorentzian manifold as decribed by GR, while the internal group of symmetries is enlarged. For the works that follow this path, including the Ashtekar-Plebanski and chiral formulations of general relativity, we refer to \cite{Krasnov-Percacci:18,Hartmann23a,Krasnov:GR,Nesti-Percacci:10,Alexander-Marciano-Smolin:14,Alexander-etal}.

\section*{Acknowledgements}

This essay was partially written in 2022 during the author's doctoral research \cite{Hartmann23a} at the University of Insubria. AH is thankful to Mario Novello for many interesting discussions on this topic (2019-2021). AH also wants to express his gratefulness to Sergio L. Cacciatori, Roberto Onofrio, Jose A. Hellay{\"e}l-Neto and Matheus J. Lazo for their encouragement to pursue this road, as well as to Robert J. Sunderland (The Niels Bohr Archive), and Thomas Hainscho (The Karl Popper Archives) for granting the author to access the files related to this research. AH acknowledge the financial support of the CNPq/FNDCT, Process 314928/2025-1. 


\begin{thebibliography}{100}
	
	\bibitem{Sabine} Sabine Hossenfelder, Minimal length scale scenarios for quantum gravity, \textit{Living Rev. Rel.} \href{https://doi.org/10.12942/lrr-2013-2}{\textbf{16}, 2 (2013)}.
	
	\bibitem{Duff-etal} M. J. Duff, L. B. Okun and G. Veneziano, Trialogue on the number of fundamental constants, \textit{JHEP} \href{https://doi.org/10.1088/1126-6708/2002/03/023}{03, 023 (2002)}.
	
	\bibitem{Matsas-etal} G. E. A. Matsas, V. Pleitez, A. Saa and D. A. T. Vanzella, The number of fundamental constants from a spacetime-based perspective, \textit{Sci. Rep.} \href{https://doi.org/10.1038/s41598-024-71907-0}{14, 22594 (2024)}.
	
	\bibitem{Novello-Antunes:24} M. Novello and V. Antunes, Fundamental units in gravitational, electromagnetic and weak (Fermi) interactions, \textit{Found. Phys.} \href{https://doi.org/10.1007/s10701-023-00741-7}{\textbf{54}, 16 (2024)}.

	\bibitem{Nesti-Percacci:08} F. Nesti and R. Percacci, Graviweak unification, \textit{J. Phys. A: Math. Theor.} \href{https://doi.org/10.1088/1751-8113/41/7/075405}{\textbf{41}, 075405 (2008)}.
	
	\bibitem{EIH} A. Einstein, L. Infeld, and B. Hoffmann, The gravitational equations and the problem of motion,\textit{ Ann. Math.} \href{https://doi.org/10.2307/1968714}{39, 65--100 (1938)}.
	
	\bibitem{Bilenky} S. Bilenky, \textit{Introduction to the Physics of Massive and Mixed Neutrinos}, 2nd Ed. Lecture Notes in Physics 947. Cham: Springer, 2018.

	\bibitem{Krasnov-Percacci:18} K. Krasnov and R. Percacci, Gravity and unification: A review, \textit{Class. Quantum Grav.} \href{https://doi.org/10.1088/1361-6382/aac58d}{\textbf{35}, 143001 (2018)}.

	\bibitem{Borsten-Duff:15} L. Borsten and M. J. Duff, Gravity as the square of Yang-Mills?, \textit{Phys. Scr.} \href{https://doi.org/10.1088/0031-8949/90/10/108012}{\textbf{90}, 108012 (2015)}.

	\bibitem{Borsten:20} L. Borsten, Gravity as the square of gauge theory: A review, \textit{Riv. Nuovo Cim.} \href{https://doi.org/10.1007/s40766-020-00003-6}{\textbf{43}, 97--186 (2020)}.
	
	\bibitem{Krasnov:GR} K. Krasnov, \textit{Formulations of General Relativity: Gravity, Spinors and Differential Forms}. Cambridge: Cambridge University Press, 2020.

	\bibitem{Alexander-Manton:23} S. Alexander and T. Manton, Pure gauge theory for the gravitational spin connection, \textit{Phys. Rev. D} \href{https://doi.org/10.1103/PhysRevD.107.064065}{\textbf{107}, 064065 (2023)}.

	\bibitem{Pauli:WB} K. {von Meyenn} (Ed.), \textit{Wolfgang Pauli: Scientific Correspondence with Bohr, Einstein, Heisenberg, a.O.}, Vol. I-IV. Heidelberg and New York: Springer-Verlag, 1979--2005.

	\bibitem{Enz} C. P. Enz, \textit{No Time to be Brief. A Scientific Biography of Wolfgang Pauli}. Oxford: Oxford University Press, 2002.
	
	
	\bibitem{Bleuler:91} K. Bleuler, Wolfgang Pauli: His scientific work and his ideas on the foundations of physics. In \textit{Geometry and Theoretical Physics}, J. Debrus and A. C. Hirshfeld, Eds. Berlin, Heidelberg: Springer-Verlag, 1991, pp.304--310. 
	
	\bibitem{Straumann:09} N. Straumann, Wolfgang Pauli and modern physics, \textit{Space Sci. Rev.} \href{https://doi.org/10.1007/s11214-009-9486-9}{\textbf{148}, 25--36 (2009)}.
	
	\bibitem{Bonanno-etal} A. Bonanno et al, 
	Critical Reflections on Asymptotically Safe Gravity, \textit{Front. Phys.} \href{https://doi.org/10.3389/fphy.2020.00269}{\textbf{8}, 269 (2020)}. 
	
	\bibitem{Buoninfante-etal} L. Buoninfante et al, Visions on Quantum Gravity, \textit{SciPost Phys. Comm. Rep.} \href{https://doi.org/10.21468/SciPostPhysCommRep.11}{\textbf{11} (2025)}.
	
	\bibitem{Landau:55} L. D. Landau, Fundamental problems, in Theoretical Physics in the Twentieth Century, A Memorial Volume to Wolfgang Pauli. (M. Fierz and V. F. Weisskopf, Eds.) New York: Interscience Publishers, 1960, pp.245--248.
	
	\bibitem{Pauli:lectures1} W. Pauli, \textit{Electrodynamics}. Pauli Lectures in Physics, vol.1. Edited by C. P. Enz. Cambridge and London: M.I.T. Press, 1973. 
	
	\bibitem{Pauli:58b} W. Pauli, \textit{Theory of Relativity}. London and New York: Pergamon Press, 1958.
	
	\bibitem{Kaluza:21} Th. Kaluza, Zum unit{\"a}tsproblem der Physik, \textit{Sitzber. kgl.-preu{\ss}. Akad. Wiss. Berlin} \textbf{1921}, 966--972. 
	
	\bibitem{Mandel:26} H. Mandel, Zur Herleitung der Feldgleichungen in der allgemeinen Relativit{\"a}tstheorie, \textit{Z. Physik} \href{https://doi.org/10.1007/BF01321980}{\textbf{39}, 136--145 (1926)}.
	
	\bibitem{Mandel:27} H. Mandel, Zur Herleitung der Feldgleichungen in der allgemeinen Relativit{\"a}tstheorie, \textit{Z. Physik} \href{https://doi.org/10.1007/BF01334021}{\textbf{45}, 285--306 (1927)}.
	
	\bibitem{FockPapers} L. D. Faddeev, L. A. Khalfin, and I. V. Komarov (eds.), Selected Works of V. A. Fock. Quantum Mechanics and Quantum Field Theory, Boca Raton: CRC Press, 2004.
	
	\bibitem{Fock:26} V. Fock, {\"U}ber die invariante Form der Wellen- und der Bewegungsgleichungen f{\"u}r einen geladenen Massenpunkt, \textit{Z. Physik} \href{https://doi.org/10.1007/BF01321989}{\textbf{39}, 226--232 (1926)}; English translation in \cite{FockPapers}.	
	
	\bibitem{Einstein:27} A. Einstein, Zu Kaluzas Theorie des Zusammenhanges von Gravitation und Elektrizit{\"a}t (zwei Mitteilungen), \textit{Sitzber. kgl.-preu{\ss}. Akad. Wiss. Berlin, Sitzung der phys.-math. Klasse} \textbf{1927}, 23--30.
	
	\bibitem{Blum-Rickles} A. S. Blum and D. Rickles (Eds.), Quantum Gravity in the First Half of the Twentieth Century: A Sourcebook. Berlin: Max Planck Institute for the History of Science, 2018.
	
	\bibitem{Klein:26a} O. Klein, Quantentheorie und f{\"u}nfdimensionale Relativit{\"a}tstheorie, \textit{Z. Physik} \href{https://doi.org/10.1007/BF01397481}{\textbf{37}, 895--906 (1926) }; Reprod. in \cite{Blum-Rickles}.
	
	\bibitem{Klein:26b} O. Klein, The atomicity of electricity as a quantum theory law, \textit{Nature} \href{https://doi.org/10.1038/118516a0}{\textbf{118}, 516 (1926)}.
	
	\bibitem{Klein:28} O. Klein, Zur f{\"u}nfdimensionale Darstellung der Relativit{\"a}tstheorie, \textit{Z. Physik} \href{https://doi.org/10.1007/BF01390677}{\textbf{46}, 188--208 (1928) }; Reprod. in \cite{Blum-Rickles}.
	
	\bibitem{Pauli:33a} W. Pauli, {\"U}ber die Formulierung der Naturgesetze mit f{\"u}nf homogenen Koordinaten. Teil I: Klassische Theorie, \textit{Ann. Phys.} \href{https://doi.org/10.1002/andp.19334100307}{\textbf{410}, 305--336 (1933)}. 
	
	\bibitem{Pauli:33b} W. Pauli, {\"U}ber die Formulierung der Naturgesetze mit f{\"u}nf homogenen Koordinaten. Teil II: Die Diracschen Gleichung f{\"u}r die Materiewellen, \textit{Ann. Phys.} \href{https://doi.org/10.1002/andp.19334100402}{\textbf{410}, 337--372 (1933)}.
		
	\bibitem{Pauli:55} W. Pauli, Einsteins Beitrag zur Quantentheorie, In \textit{Albert Einstein, als Philosoph und Naturforscher}, edited by A. P. Schilpp, Stuttgart: W. Kohlhammer Verlag, 1955, pp.74--83.
		
	\bibitem{Einstein:49} A. Einstein, Bemerkungen zu den in diesem Bande vereinigten Arbeiten, In \textit{Albert Einstein, als Philosoph und Naturforscher}, pp.493--511.
	
	\bibitem{Enz-Meyenn} C. P. Enz and K. von Meyenn (eds), \textit{Wolfgang Pauli Writings on Physics and Philosophy}. Berlin, Heidelberg: Springer-Verlag, 1994.	
		
	\bibitem{Pauli:58} W. Pauli, Zur {\"a}lteren und neueren Geschichte des Neutrinos, In \cite{Meyenn:84}, pp.156-180; English transl. in \cite{Enz-Meyenn}, pp.193--217.	
	
	\bibitem{Pais:53} A. Pais, Isotopic spin and mass quantization, \textit{Physica} \href{https://doi.org/10.1016/S0031-8914(53)80098-4}{\textbf{19}, 869--887 (1953)}.
	
	\bibitem{Pauli:53} W. Pauli, Discussion remarks at Lorentz Kamerlingh Omnes Conference, \textit{Physica} \href{https://doi.org/10.1016/S0031-8914(53)80098-4}{\textbf{19}, 887 (1953)}.
	
	\bibitem{Schrodinger:32} E. Schr{\"o}dinger, Diracsches Elektron im Schwerefeld I, Sitzber. kgl.-preu{\ss}. Akad. Wiss. Berlin, Sitzung der phys.-math. Klasse, pp.105-128 (1932); Reprod. in \cite{Blum-Rickles}; English transl. in \textit{Gen. Rel. Grav. }\href{https://doi.org/10.1007/s10714-019-2626-y}{\textbf{52}, 4 (2020)}.
	
	\bibitem{Bargmann:32} V. Bargmann, Bemerkungen zur allgemein-relativistischen Fassung der Quantentheorie, \textit{Sitzber. kgl.-preu{\ss}. Akad. Wiss. Berlin, Sitzung der phys.-math. Klasse} \textbf{24}, 346--354 (1932). English transl. in \textit{Preprint} \href{https://doi.org/10.48550/arXiv:2503.12488}{2503.12488 [physics.hist-ph]}.
	
	\bibitem{Straumann:00} N. Straumann, On Pauli's invention of non-Abelian Kaluza-Klein theory in 1953, \textit{Preprint} \href{https://doi.org/10.48550/arXiv.gr-qc/0012054}{0012054 [gr-qc]}.
	
	\bibitem{Straumann:20} N. Straumann, Hermann Weyl's space-time geometry and the origin of gauge theory 100 years ago, In: \textit{One Hundred Years of Gauge Theory. Past, Present and Future Perspectives}, edited by Silvia {De Bianchi} and C. Kiefer, Fundamental Theories of Physics 199. Cham: Springer Verlag, 2020, pp.3--23.
	
	\bibitem{ORaifeartaigh} L. {O'Raifeartaigh}, \textit{The Dawning of Gauge Theory}, Princeton: Princeton University Press, 1997.
	
	\bibitem{Gulmanelli} P. Gulmanelli, \textit{Su una Teoria dello Spin Isotopico}. Pubblicazioni della Sezione di Milano dell'Istituto Nazionale di Fisica Nucleare. Milano: Casa Editrice Pleion, 1954. English transl. in \textit{Preprint} \href{https://doi.org/10.48550/arXiv:2311.08261}{2311.08261 [physics.hist-ph]}.
	
	\bibitem{Fock:29} V. A. Fock, Geometrisierung der Diracschen theorie des elektrons, \textit{Z. Physik} \href{https://doi.org/10.1007/BF01339714}{\textbf{57}, 261 (1929)}. Also reproduced in \cite{Blum-Rickles}.
	
	\bibitem{Hartmann23a} A. E. S. Hartmann, \textit{Clifford algebra automorphisms in Theoretical Physics. A discussion on the role of spin connection in gravity and weak interactions}. PhD Thesis, Universit{\`a} degli Studi dell'Insubria, 2023.

	\bibitem{Tolksdorf:01} J. Tolksdorf, Clifford modules and generalized Dirac operators, \textit{Int. J. Theor. Phys.} \href{https://doi.org/10.1023/A:1003739512254}{\textbf{40}, 191--209 (2001)}.
	
	\bibitem{Pauli-Heisenberg} W. Heisenberg and W. Pauli, On the isospin group in the theory of the elementary particles, Unpublished Preprint, Reprinted in \cite{Heisenberg:GW}, Series A-3, pp.337--351.

	\bibitem{Heisenberg:GW} W. Blum, H.P. D{\"u}rr, and H. Rechenberg (eds), \textit{Werner Heisenberg Gesammelte Werke, Collected Works}. Berlin, Heidelberg: R. Piper GmbH \& Co KG Verlag, 1983--1993.
	
	\bibitem{Heisenberg-Durr} H.-P. D{\"u}rr, W. Heisenberg, H. Mitter, S. Schlieder, and K. Yamazaki, Zur Theorie der Elementarteilchen, \textit{Z. Nat. A} \href{https://doi.org/10.1515/zna-1959-5-601}{\textbf{14}, 441--485 (1959)}; Reprinted in \cite{Heisenberg:GW}, Series A-3, pp.352--396.
	
	\bibitem{Weinberg:80a} S. Weinberg, Conceptual foundations of the unified theory of weak and electromagnetic interactions, \textit{Rev. Mod. Phys.} \href{https://doi.org/10.1103/RevModPhys.52.515}{\textbf{52}, 515 (1980)}.
	
	\bibitem{Shifman} M. Shifman, From Heisenberg to supersymmetry, \textit{Fortschr. Phys.} \href{https://doi.org/10.1002/1521-3978(200205)50:5/7<552::AID-PROP552>3.0.CO;2-N}{\textbf{50}, 552--561 (2002)}.
	
	\bibitem{Nambu} Y. Nambu, Energy gap, mass gap, and spontaneous symmetry breaking, \textit{Int. J. Mod. Phys. A} \href{https://doi.org/10.1142/S0217751X1005055X}{\textbf{25}, 4141--4148 (2010)}.
	
	\bibitem{Cassidy:81} D. Cassidy, Cosmic ray showers, high energy physics, and quantum field theories: Programmatic interactions in the 1930s, Historical Studies in the Physical Sciences \href{https://doi.org/10.2307/27757488}{\textbf{12}, 1--39 (1981)}.
	
	\bibitem{Einstein:19} A. Einstein, Spielen Gravitationsfelder im Aufbau der materiellen Elementarteilchen eine wesentliche Rolle? Sitzber. kgl.-preu{\ss}. Akad. Wiss. Berlin, Sitzung der phys.-math. Klasse, pp. 349-356 (1919).
	
	\bibitem{Meyenn:84} K. von Meyenn (Ed.), \textit{Physik und Erkenntnistheorie}, Braunschweig: Springer, 1984.
	
	
	\bibitem{Pauli:36b} W. Pauli, Raum, Zeit und Kausalit{\"a}t in der modernen Physik, \textit{Scientia} \textbf{59}, 65-79 (1936). English transl. in \cite{Enz-Meyenn}, pp.95--105.
		
	\bibitem{gil28} G. Gamow, D. Ivanenko and L. Landau, World constants and transition limiting, \textit{Zh. Russ. Fiz.-Khim. O-va., Chast Fiz.} \textbf{60}, 13 (1928). Republication in \textit{Phys. Atom. Nuclei}  \href{https://doi.org/10.1134/1.1495650}{\textbf{65}, 1373--1375 (2002)}.
	
	\bibitem{BSC-DIR-291209t} NBA, Niels Bohr Archive, KU Copenhagen, BSC-DIR-291209t.
	
	\bibitem{BSC-DIR-292312f} NBA, Niels Bohr Archive, KU Copenhagen, BSC-DIR-291223f.
	
	\bibitem{Heisenberg:30} W. Heisenberg, Die Selbstenergie des Elektrons, \textit{Z. Physik} \href{https://doi.org/10.1007/BF01397404}{\textbf{65}, 4--13 (1930)}.
	
	\bibitem{Jensen:00} C. Jensen, \textit{Controversy and Consensus: Nuclear Beta Decay 1911--1934}. Basel: Birkh{\" a}user, 2000.
	
	\bibitem{Kragh:17} H. Kragh, \enquote*{Let the stars shine in peace!} Niels Bohr and stellar energy, 1929-1934, \textit{Annals of Science} \href{https://doi.org/10.1080/00033790.2017.1318171}{\textbf{74}, 126--148 (2017)}.
	
	\bibitem{Kragh:16} H. Kragh, \textit{Varying Gravity. Dirac's Legacy in Cosmology and Geophysics}, Cham: Birkh{\"a}user, 2016, pp.30--31.
	
	\bibitem{Wataghin:36c} G. Wataghin, Sulle forze d'inerzia secondo la teoria quantistica della gravitazione, \textit{La Ricerca Scientifica} \textbf{7} (Serie 2, 5--6), 341 (1936). Reproduced in \cite{Hartmann23a}.
	
	\bibitem{Hagar:14} A. Hagar, Squaring the circle: Gleb Wataghin and the prehistory of quantum gravity, \textit{Studies in History and Philosophy of Modern Physics} \href{https://doi.org/10.1016/j.shpsb.2013.07.005}{\textbf{46}, 217--227 (2014)}.
	
	\bibitem{Rossi:15} A. Rossi, \textit{La storia della Gravit{\`a} Quantistica: Dalla nascita della Relativit{\`a} Generale al secondo dopoguerra}. PhD Thesis, Universit{\`a} degli Studi di Padova, 2015.
	
	\bibitem{Jordan:38} P. Jordan, Zur empirischen Kosmologie, \href{https://doi.org/10.1007/BF01679076}{\textit{Naturwissenschaften} \textbf{26}, 417--421 (1938)}.
	
	\bibitem{Dubois} Eve-Aline Dubois and A. F{\"u}zsa, Comments on P. Jordan's Cosmological Model, \href{https://doi.org/10.3390/universe6060082}{\textit{Universe} \textbf{2020}, 6 (6), 82.}
	
	\bibitem{Fermi:34a} E. Fermi, Tentativo di una teoria dei raggi $\beta$, Nuovo Cim. \href{https://doi.org/10.1007/BF02959820}{\textbf{11}, 1--19 (1934)}.
	
	\bibitem{Sudarshan} E. C. G. and R. E. Marshak, Chirality invariance and the universal Fermi interaction, \textit{Phys. Rev.} \href{https://doi.org/10.1103/PhysRev.109.1860.2}{\textbf{109}, 1860 (1958)}.
	
	\bibitem{Feynman} R. P. Feynman and M. Gell-Mann, Theory of the Fermi interaction, \textit{Phys. Rev.} \href{https://doi.org/10.1103/PhysRev.109.193}{\textbf{109}, 193 (1958)}.
	
	\bibitem{DeWitt} C{\'e}cile M. DeWitt and D. Rickles, eds. \textit{The Role of Gravitation in Physics. Reports from the 1957 Chapel Hill Conference}. Max Planck Research Library for the History and Development of Knowledge 5. Berlin: Edition Open Access, 2011. 

	\bibitem{KPA} KPA, Karl Popper Archives, AAU Klagenfurt, Box 355, Folder 26.
	
	\bibitem{Popper:Suche} K. R. Popper, \textit{Auf der Suche nach einer besseren Welt}, 10. Auflage, Piper Verlag GmbH, M{\"u}nchen, 1999.
	
	\bibitem{Brill-Wheeler} D. R. Brill and J. A. Wheeler, Interaction of neutrinos and gravitational fields. \textit{Rev. Mod. Phys} \href{https://doi.org/10.1103/RevModPhys.29.465}{\textbf{29}, 465 (1957)}.
	
	\bibitem{Wheeler:59} J. A. Wheeler, Neutrinos, gravitation and geometry, In \textit{Rendiconti della Scuola Internazionale di Fisica Enrico Fermi, Varenna sul lago di Como, 29 giugno - 11 luglio 1959}, edited by L. A. Radicati. Bologna: Zanichelli, 1961, pp.67--196.
	
	\bibitem{Inomata65} A. Inomata and W. A. McKinley, Geometric theory of neutrinos, \textit{Phys. Rep.} \href{https://doi.org/10.1103/PhysRev.140.B1467}{\textbf{140}, 1467 (1965)}. 

	\bibitem{Okun:91} L. B. Okun, The fundamental constants of physics, \textit{Sov. Phys. Usp.}  \href{https://doi.org/10.1070/PU1991v034n09ABEH002475}{\textbf{34}, 818 (1991)}.
	
	\bibitem{Okun:02} L. B. Okun, On the article of G. Gamow, D. Ivanenko, and L. Landau \enquote{World constants and limiting transition}, \textit{Phys. Atom. Nuclei}  \href{https://doi.org/10.1134/1.1495649}{\textbf{65}, 1370 (2002)}.
	
	\bibitem{BSC-DIR-291126t} NBA, Niels Bohr Archive, KU Copenhagen, BSC-DIR-291126t.
	
	\bibitem{Treder:75} H.-J. Treder, Zur unitarisierten Gravitationstheorie mit lang- und kurzrechweitigen Termen (mit ruhmasselosen und schweren Gravitonen), \textit{Ann. Physik} \href{https://doi.org/10.1002/andp.19754870509}{{\bf 487}, 383--400 (1975)}.
	
	\bibitem{Treder:76} H.-J. Treder, Gravitation and universal Fermi coupling in General Relativity, \textit{Found. Phys.} \href{https://doi.org/10.1007/BF00715106}{\textbf{6}, 527--538 (1976)}.
	
	\bibitem{Treder:87} H.-J. Treder, Hermitizit{\"a}t und Eichinvarianz, \textit{Ann. Physik} \href{https://doi.org/10.1002/andp.19874990210}{{\bf 499}, 137--144 (1987)}.
	
	\bibitem{Hartle} J. B. Hartle, Long-range weak forces and cosmology, \textit{Phys. Rev. D} \href{https://doi.org/10.1103/PhysRevD.1.394}{\textbf{1}, 394 (1970)}. 
	
	\bibitem{Novello-Rotelli:72} M. Novello and P. Rotelli, The cosmological dependence of weak interactions, \textit{J. Phys. A: Gen. Phys.} \href{https://doi.org/10.1088/0305-4470/5/10/014}{\textbf{5}, 1488--1494 (1972)}.
	
	\bibitem{Novello-Ligia:85} M. Novello and Ligia M. C. S. Rodrigues, A unified model for gravity and weak interactions, \textit{Lett. Nuovo Cim.} \href{https://doi.org/10.1007/BF02751923}{\textbf{43}, 292--296 (1985)}. \textit{Preprint:} CBPF-NF--063/84.
	
	\bibitem{nov89} M. Novello, Does there exist a gravitational analogue of the electro-weak unification? (1989). \textit{Preprint:} CBPF-NF--009/89.
	

	\bibitem{nov07} M. Novello, A spinor theory of gravity and the cosmological framework, \textit{J. Cosm. Astropart. Phys.} \href{https://doi.org/10.1088/1475-7516/2007/06/018}{\textbf{06}, 1--18 (2007)}.
	
	\bibitem{novhart21a} M. Novello and A. E. S. Hartmann, From weak interaction to gravity, \textit{Int. J. Mod. Phys. A} \href{https://doi.org/10.1142/S0217751X21500512}{\textbf{36}, 2150051 (2021)}.
	
	\bibitem{Stuck:Papers} \textit{E.C.G. Stueckelberg, An Unconventional Figure of Twentieth Century Physics. Selected Scientific Papers with Commentaries}, edited by J. Hacki, H. Ruegg and G. Wanders. Basel: Birkh{\"a}user Verlag, 2009.
	
	\bibitem{Lee:01} T. D. {Lee}, The weak interaction: Its history and impact on physics, \textit{Int. J. Mod. Phys. A} \href{https://doi.org/10.1142/S0217751X01005225}{\textbf{16}, 3633 (2001)}.
	
	\bibitem{Pauli:56} W. Pauli, The theory of relativity and science, \textit{Helv. Phys. Acta Suppl.} \textbf{4}, 282-286 (1956); Reprinted in \cite{Enz-Meyenn}, pp.107--111.
	
	\bibitem{Ivanenko-Sokolow} D. Ivanenko and A. Sokolow, Self-interaction of neutrons and protons, \textit{Nature} \href{https://doi.org/10.1038/138684a0}{\textbf{138}, 684 (1936)}.
	
	\bibitem{Onofrio:13a} R. Onofrio, On weak interactions as short-distance manifestations of gravity, \textit{Mod. Phys. Lett. A} \href{https://doi.org/10.1142/S0217732313500223}{\textbf{28}, 1350022 (2013)}.
	
	\bibitem{Onofrio:13b} R. Onofrio, Proton radius puzzle and quantum gravity at the Fermi scale. \textit{Eur. Phys. Lett.} \href{https://doi.org/10.1209/0295-5075/104/20002}{\textbf{104}, 20002 (2013)}.
	
	\bibitem{Onofrio:14} R. Onofrio, High-energy density implications of a gravitoweak unification scenario. \textit{Mod. Phys. Lett. A} \href{https://doi.org/10.1142/S0217732313501873}{\textbf{29}, 1350187 (2014)}.
	
	\bibitem{Onofrio:24} N. Alden and R. Onofrio, Bounds to strong gravity from electron-positron annihilations near threshold, \textit{Phys. Rev. D} \href{https://doi.org/10.1103/PhysRevD.109.115021}{\textbf{109}, 115021 (2024)}.
	
	\bibitem{Onofrio:25} R. Onofrio, A. R. H. Smith, and Lorenza Viola, Testing the weak equivalence principle for nonclassical matter with torsion balances, \textit{Phys. Rev. D} \href{https://doi.org/10.1103/10.1103/r2ts-fsjj}{\textbf{112}, 124014 (2025)}.
	
	\bibitem{Onofrio:26} N. Alden and R. Onofrio, On the possible role of strong gravity in toponium, \textit{Mod. Phys. Lett. A}	\href{https://doi.org/10.1142/S0217732326501816}{\textbf{41}, 2650181 (2026)}.
	
	\bibitem{Nesti-Percacci:10} F. Nesti and R. Percacci, Chirality in unified theories of gravity, \textit{Phys. Rev. D} \href{https://doi.org/10.1103/PhysRevD.81.025010}{\textbf{81}, 025010 (2010)}.
	
	\bibitem{Alexander-Marciano-Smolin:14} S. Alexander, A. Marcian{\`o} and L. Smolin, Gravitational origin of the weak interaction's chirality, \textit{Phys. Rev. D} \href{https://doi.org/10.1103/PhysRevD.89.065017}{\textbf{89}, 065017 (2014)}.
	
	\bibitem{Alexander-etal} S. Alexander, B. Alexandre, J. Magueijo, and M. Pezzelle, Spontaneous symmetry breaking in graviweak theory, \textit{Int. J. Mod. Phys. D} \href{https://doi.org/10.1142/S0218271826500367}{\textbf{35}, 2650036 (2026)}.
\end{thebibliography}

\end{document}